\documentclass[ASNA,twocolumn]{USG} 
\usepackage{anyfontsize} %

\usepackage{colortbl}   
\usepackage{xcolor}     
\usepackage{xurl}
\usepackage{steinmetz}
\usepackage{subcaption}
\graphicspath{{./images/}}
\specialissue{Morphologic Hard and Soft Tissue Changes following Tooth
Extraction in Different Maxilla and Mandible Anatomic Areas: Current
Knowledge, Prognostic Factors Analysis, and Clinical Management}
\usepackage{graphicx}
\usepackage{subcaption}

\articletype{RESEARCH ARTICLE}%
\subarticletype{Particle Technology and Fluidization}

\received{XX Month Year}
\revised{XX Month Year}
\accepted{XX Month Year}
\journal{Journal Name}
\volume{0}
\copyyear{Year}
\startpage{1}
\articledoi{10.1002/0000}

\begin{document}
\title{Routed device-independent quantum key distribution with standard optics tools}
\transtitle{Routed DI-QKD}
\subtranstitle{Routed DI-QKD}
\author[1]{Anthony Brendan}
\author[1]{Makoto Ishihara}
\author[2]{Jonatan Bohr Brask}
\author[2]{Ulrik Lund Andersen}
\author[1,3]{Masahiro Takeoka}



\authormark{BRENDAN \textsc{et al.}}
\titlemark{Routed device-independent quantum key distribution with standard optics tools}
\address[1]{\orgdiv{Department of Electronics and Electrical Engineering, }\orgname{Keio University, }%
\orgaddress{\state{3-14-1 Hiyoshi, Kohoku-ku Yokohama 223-8522, }\country{Japan}}}

\address[2]{\orgdiv{Center for Macroscopic Quantum States (bigQ), Department of Physics, }\orgname{Technical University of Denmark, }%
\orgaddress{\state{2800 Kongens Lyngby, }\country{Denmark}}}

\address[3]{\orgname{National Institute of Information and Communications Technology (NICT), }%
\orgaddress{\state{Koganei, Tokyo 184-8795, }\country{Japan}}}


\corres{Masahiro Takeoka (\email{takeoka@elec.keio.ac.jp})}





\keywords{Quantum key distribution | Device independent | Bell violation | Optics}


\abstract[ABSTRACT]{Device-independent quantum key distribution (DI-QKD) promises unconditional security without requiring a detailed characterization of the quantum devices. However, the high detection efficiencies required for loophole-free Bell tests severely restrict the achievable transmission distance due to photon losses. Recently, routed DI-QKD has been revisited to extend achievable distances through local Bell tests. Nevertheless, these explorations investigated the protocol with single-photon sources and Pauli measurements, which are not experimentally trivial to realize.

In this paper, we propose a routed DI-QKD protocol consisting of only standard quantum optics tools such as two-mode squeezed states, displacement operations and on-off detectors. We numerically compute the key rate of our proposed setup and show that it outperforms unrouted scenario by reducing efficiency thresholds up to 10 \%.}

 \transabstract[transABSTRACT]{D}




\copyright{Copyright Statement
\\[5pt]
  ©  2024 XXXX}


\maketitle


\section{Introduction}\label{sec1}
Quantum key distribution~\cite{BB84, B92, E91} promises information-theoretically secure key exchange between two parties. In practice however, it requires a full characterization and trust of all devices used in the implementation, which is not trivial. Any deviation between theoretical model of the setup and the practical implementation can be exploited by an adversary, Eve, rendering all keys exchanged insecure~\cite{Lydersen2010Hacking, Gerhardt2011Full-field}. Device-independent quantum key distribution (DI-QKD) serves as a potential solution to this issue, by treating the setup as a black box from the start, and certifying the devices through observing Bell violations \cite{Acin2007, Pironio2009}. 

To perform loophole-free Bell tests requires high overall efficiencies \cite{Zapatero2023, Primaatmaja2023}, thus the record for photonic demonstrations with spontaneous parametric down-conversion (SPDC) sources is 220 m \cite{Liu2022DIQKD}. One method of overcoming this limit is to employ heralding schemes based on single-photon interference \cite{Steffinlongo2024LongDistance, Ishihara2025LongDistance, Moradi2026LongRange}, and the most recent demonstration of such a protocol is able to achieve a distance of 100 km \cite{Lu2026DIQKD} using a pair of trapped single Rydberg atoms. 


A promising alternative for relaxing the stringent efficiency requirements of DI-QKD is provided by routed Bell tests ~\cite{LPP24,TW24,LLPP25}. The underlying idea is to exploit the possibility of performing additional Bell tests over short distances, where transmission losses can be minimized. In a routed configuration, one part of an entangled state is measured by Alice, while the other is randomly directed either to a nearby measurement station, Charlie, or to a distant station, Bob. The correlations observed between Alice and Charlie provide additional information about the quantum state and the incompatibility of Alice’s measurements. Since Alice employs the same measurement devices irrespective of the selected route, these local correlations constrain the information available to an adversary in the key-generation rounds involving Bob. Consequently, secure key generation can become possible at higher transmission losses than in a conventional, unrouted configuration. This configuration is also compatible with the aforementioned single-photon interference protocol ~\cite{KBS26}.

While previous theoretical studies have demonstrated substantial improvements in loss tolerance using routed Bell tests, their experimental realization remains challenging. In particular, several proposals rely on high-quality single-photon sources and the implementation of Pauli measurements on photonic qubits. An important open question is therefore whether a comparable routing advantage can be obtained using readily available optical resources, such as squeezed-light sources, displacement operations and on-off photodetectors.

In this paper, we propose a routed DI-QKD protocol that exclusively implements standard quantum optics tools, namely two-mode squeezed states generated from SPDC, displacement operations, and detectors that discriminate only vacuum and non-vacuum states (on-off detectors). In contrast to Refs. ~\cite{Steffinlongo2024LongDistance,MMcBS23}, we do not require demanding elements such as single-photon sources and single-photon detectors. We compute key rates of our protocol with numerical methods developed in Refs. \cite{NPA08,NPS14,BFF} and employ noisy preprocessing \cite{Ho2020Noisy} where genuine parties introduce controlled noise into their classical outputs to reduce Eve's knowledge on their final key. Our results show that the advantage of routed setups can also be shown with experimentally accessible resources, and determine efficiency thresholds for which an advantage is observable.

 \section{Routed DI-QKD Setup}\label{sec2}

\begin{figure*}[!tbp]
\centerline{\includegraphics[width=\textwidth,height=0.2\textheight]{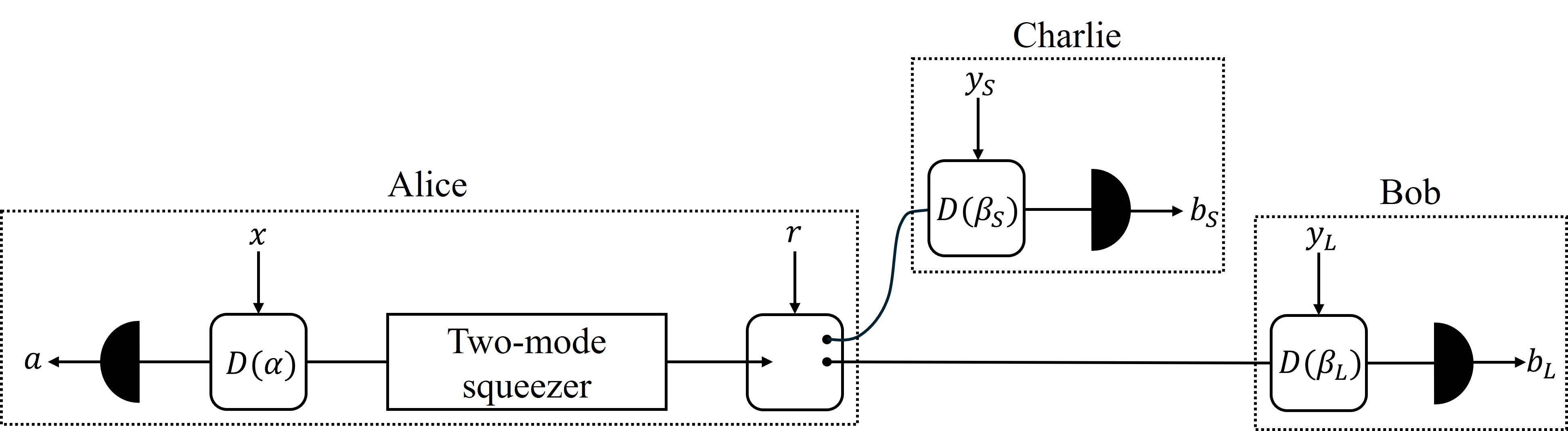}}
\caption{\textbf{Our routed DIQKD setup}. Alice prepares a two-mode squeezed vacuum state and transmits one mode to an optical switch. According to switch input $r$, it routes to Charlie or Bob. If $r=S (L)$, then Alice and Charlie (Bob) perform a displacement operation succeeded by measurement with an on-off detector. We assume that the switch is in Alice's safe laboratory in practice~\cite{LLPP25}, but we evaluate security for a scenario in which Eve has full control of the switch. \label{fig1}}
\hrule height 0.4pt
\end{figure*}

The DIQKD protocol considered here is based on the direct transmission protocol in Appendix C of Ref. \cite{Ishihara2025LongDistance}. However, compared to their protocol, there is an addition of an optical switch. The setup of our protocol is illustrated in Fig.~\ref{fig1}. In our routed DI-QKD protocol, Alice prepares a two-mode squeezed state with mean photon number $\mu$ and transmits one of the modes to a pure-loss channel to her laboratory, which we model as a beamsplitter with transmissivity $\eta_{A_C}$. The other mode is transmitted to either Charlie's or Bob's laboratory depending on the input of the optical switch $r\in\{S,L\}$. 

In each round, Alice, Charlie and Bob randomly select their displacement settings $x \in \{0,1\}$, $y_S \in \{0,1\}$ and $y_L \in \{0,1,2\}$, respectively. The combination of settings $(x, y_S, y_L)$ determines whether the round is a key-generation round or a Bell-test round. On a key generation round, the mode is always routed to Bob ($r=L$, and he selects the displacement setting $y_L^*=2$. Alice performs a displacement with setting $x^*=0$. Alice (Bob) performs a measurement with an on-off detector with  dark-count probability $p_{\text{DC}}$ and detection efficiency $\eta_{A_D}$ ($\eta_{B_{D_L}}$), recording outcomes $a\in\{0,1\}$ ($b_L\in\{0,1\}$). Here, we map Bob's channel loss with efficiency $\eta_{B_{C_L}}$. We assign ``0'' when the detector does not click, and ``1'' to a click.

On a Bell test round, the input $r\in\{S,L\}$ is randomly chosen. If $r=S$, the mode is routed to Charlie, and we assume a lossy channel with efficiency $\eta_{B_{C_S}}$, and he randomly chooses displacement settings $y_S\in\{0,1\}$ and performs measurements with an on-off detector with detection efficiency $\eta_{B_{D_S}}$, recording outcomes $b_S\in\{0,1\}$. Otherwise, the mode is routed to Bob, and he performs a displacement measurement according to his selection $y_L\in\{0,1\}$, obtaining outcomes $b_L\in\{0,1\}$. We derive the resulting probability distributions of both scenarios in Appendix A. 

To enhance robustness against losses, we implement noisy preprocessing in our protocol. Prior to the error correction step, Alice flips her key bits with probability $p_n$. Although this reduces the correlations between Alice and Bob, it can also reduce Eve’s information about Alice’s key. The decrease in Eve's information may outweigh the increase in error correction cost.

\section{Numerical Optimization}\label{sec3}
We focus only on evaluating the asymptotic performance of our protocol, in the asymptotic limit of infinitely many rounds. To evaluate the key rate of our protocol, we must describe the states of interest during the protocol: Alice prepares $\sigma_{AB_SE}$ during the protocol, here $A$, $B_S$ and $E$ denote Alice's, Charlie's and Eve's subsystem respectively. Charlie measures $B_S$ if the state is routed to him. If it is sent to Bob however, we must consider that Eve is free to perform an arbitrary isometric channel attack $V_{B_SE}$~\cite{TW24,LPP24,LLPP25} such that $(\mathbb{I}_A\otimes V_{B_SE})\sigma_{AB_SE}(\mathbb{I}_A\otimes V^\dagger_{B_SE})\xrightarrow{}\rho_{AB_LE}$, where $B_L$ is Bob's subsystem and $\mathbb{I}$ is the identity operator. We denote Alice's, Charlie's and Bob's POVM elements as $M^{A}_{a|x}$, $M^{B_S}_{b_S|y_S}$ and $M^{B_L}_{b_L|y_L}$ respectively. The resulting honest probability distribution can be represented as:
\begin{align}
\begin{split}
    p(a,b_S|x,y_S)&=\text{Tr}[\sigma_{AB_SE}(M_{a|x}^A\otimes M_{b_S|y_S}^{B_S})],\\
    p(a,b_L|x,y_L)&=\text{Tr}[\rho_{AB_LE}(M_{a|x}^A\otimes M_{b_L|y_L}^{B_L})].
\end{split}
\end{align}

The Devetak-Winter \cite{DW} key rate formula $R$ can be expressed as: 
\begin{equation}\label{eq:DW}
    R =H(A|x^*E)-H(A|x^*y_L^*),
\end{equation}
where $H(A|x^*E)$ is the conditional von Neumann entropy between Alice and Eve of key generation rounds, and $H(A|x^*y_L^*E)$ is the classical Shannon entropy between Alice and Bob, representing their error correction cost. The latter term is trivial to compute, however the former is not, as it involves Eve's uncharacterized subsystem. Therefore, we instead compute a lower bound on the quantity according to the honest distribution: 

\begin{equation}\label{eq:opt}
\begin{aligned}
\inf_{\sigma_{AB_SE},\rho_{AB_LE},M^{a|x}_A,M^{b_S|y_S}_{B_S},M^{b_L|y_L}_{B_L}} H(A|x^*E)\\
    \text{s.t.} \quad\text{Tr}[\sigma_{AB_S}(M^{a|x}_A\otimes M^{b_S|y_S}_{B_S})]&=p(a,b_S|x,y_S)\\
    \text{Tr}[\rho_{AB_L}(M^{a|x}_A\otimes M^{b_L|y_L}_{B_L})]&=p(a,b_L|x,y_L)\\
       [M^{a|x}_A,M^{b_S|y_S}_{B_S}]=[M^{a|x}_A,&M^{b_L|y_L}_{B_L}]=0,\\
    [M^{b_S|y_S}_{B_S},M^{b_L|y_L}_{B_L}]=0\hspace{1em}&\forall a,x,b_{S/L},y_{S/L}\\
\end{aligned}
\end{equation}

where $[A,B]$ is the commutation operator. The optimization here is however challenging, as we're concerned with both states $\rho_{AB_SE}$ and $\sigma_{AB_LE}$. Nevertheless we are able to reparametrize our function and perform the following transformation on our measurement operators instead: $(\mathbb{I}_A\otimes V^{\dagger}_{B_SE})M^{a|x}_A\otimes M^{b_S|y_S}_{B_S}(\mathbb{I}_A\otimes V^{\dagger}_{B_SE})\rightarrow M^{a|x}_A\otimes N^{b_S|y_S}_{B_SE}$. Then, we have the following reparametrized problem:
\begin{equation}\label{eq:optRep}
\begin{aligned}
\inf_{\rho_{AB_LE},M^{a|x}_A,N^{b_S|y_S}_{B_SE},M^{b_L|y_L}_{B_L}} H(A|x^*E)\\
    \text{s.t} \quad\text{Tr}[\rho_{AB_LE}(M^{a|x}_A\otimes N^{b_S|y_S}_{B_SE})]&=p(a,b_S|x,y_S)\\
    \text{Tr}[\rho_{AB_L}(M^{a|x}_A\otimes M^{b_L|y_L}_{B_L})]&=p(a,b_L|x,y_L)\\
    [M^{a|x}_A,N^{b_S|y_S}_{B_SE}]=[M^{a|x}_A,M^{b_L|y_L}_{B_L}]&=0 \hspace{1em}\forall a,x,b_{S/L},y_{S/L}\\
\end{aligned}
\end{equation}

Due to Eve's arbitrary transformation $V$, we cannot impose that Charlie's and Bob's operators commute. It was shown in Refs. \cite{LLPP25,TW24} that such reparametrizations do not result in a looser infimum.

To incorporate noisy preprocessing into our numerical optimization, our honest distribution $p$ becomes: 
\begin{align}
\begin{split}
    p'(a,b_r|x,y_r)&=(1-p_n)p(a,b_r|x,y_r)+p_np(a\oplus1,b_r|x,y_r),
\end{split}
\end{align}
for a noisy processing probability $p_n$ which we optimize for, $\oplus$ the bitwise XOR operation and $r=\{S,L\}$. 

As for the error correction cost, it is given by:
\begin{equation}
    H(A|x^*y_L^*)=\sum_{a,b_L\in\{0,1\}}H(p'(a,b_L|x^*,y_L^*))-\sum_{b_L\in\{0,1\}}H(p'(b_L|y_L^*)),
\end{equation}
where $H(x)=-x\log_2(x)$ and $p'(b_L|y_L^*)=\sum_{a\in\{0,1\}}p'(a,b_L|x^*,y_L^*)$. 

To solve the optimization in Eq.~(\ref{eq:optRep}), we use a sequence of semidefinite programs (SDP) known as the Navascu{\'{e}}s-Pironio-Ac{\'{i}}n (NPA) hierarchy developed in Refs. \cite{NPA08, NPS14} and the numerical framework in Refs. \cite{BSS14,BFF} to find a lower bound on the infimum (We detail them and the resulting optimization problem in Appendix B). 
We use the NCPOL2SDPA Python library \cite{NCPOL2SDPA} to formulate the optimization problem into a SDP problem and solve it using the MOSEK package \cite{MOSEK}.

\section{Results}\label{sec4}
In this section, we present the results of our numerical lower bounds on the key rate of the proposed routed DI-QKD protocol. We assume Alice and Charlie have the same efficiencies $\eta_A=\eta_{B_S}$, which is a product of the channel and detector efficiencies. We model the channel loss as 0.2 dB/km which corresponds to a channel efficiency of $10^{-0.02L}$, where $L$ is the distance in kilometers from the source. We assume that Alice's and Charlie's detectors are located directly by the source. Furthermore, all detectors are assumed to have the same dark count probabilities $p_{\text{DC}}=10^{-6}$. We set the number of Gauss-Radau quadratures to $m=8$ and the NPA level to $2$. 

\begin{figure*}[!t]
    \centering
    \begin{minipage}[t]{0.49\textwidth}
        \centering
        \includegraphics[width=\linewidth]{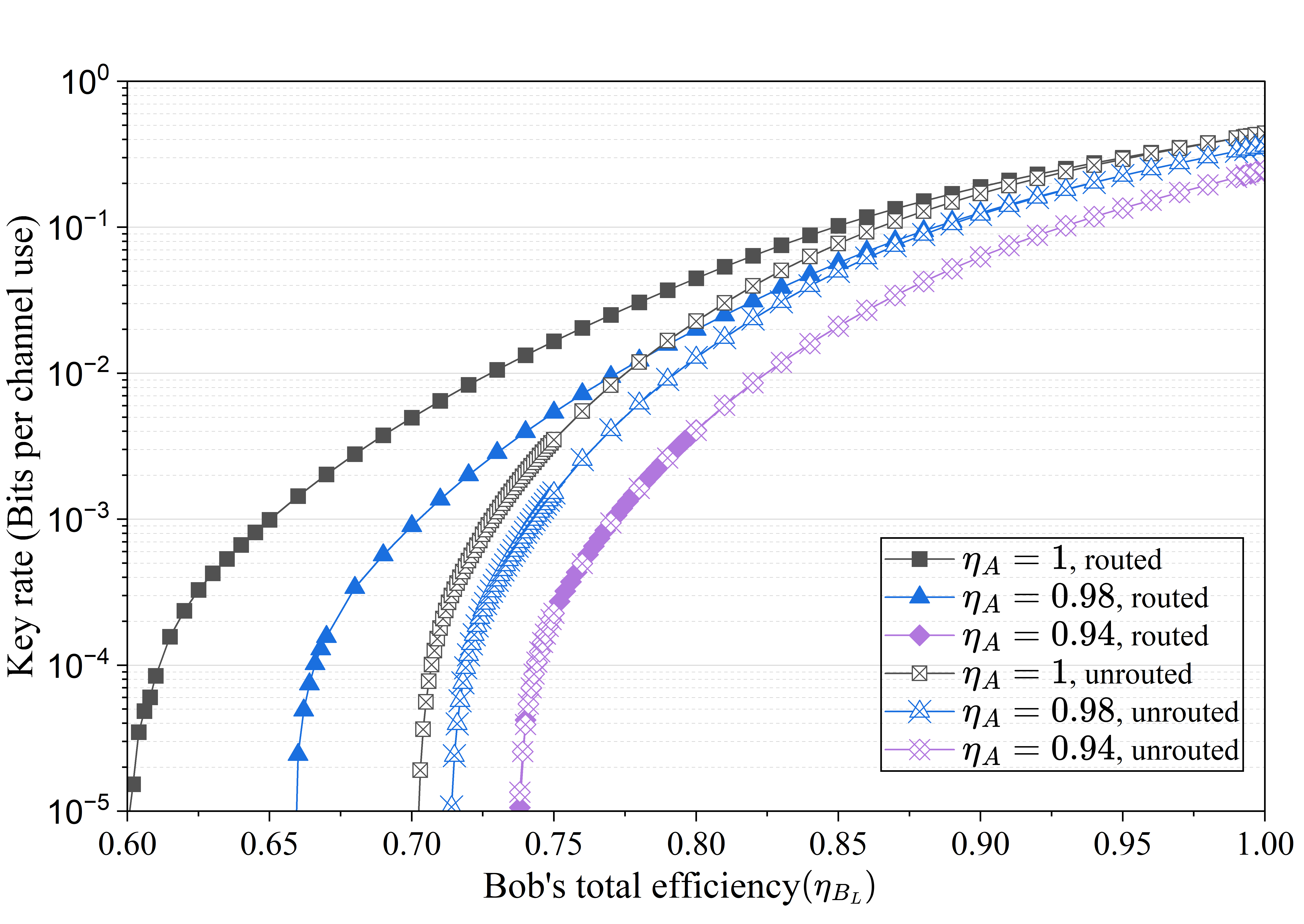}\\
        {\small (a)}
    \end{minipage}\hfill
    \begin{minipage}[t]{0.49\textwidth}
        \centering
        \includegraphics[width=\linewidth]{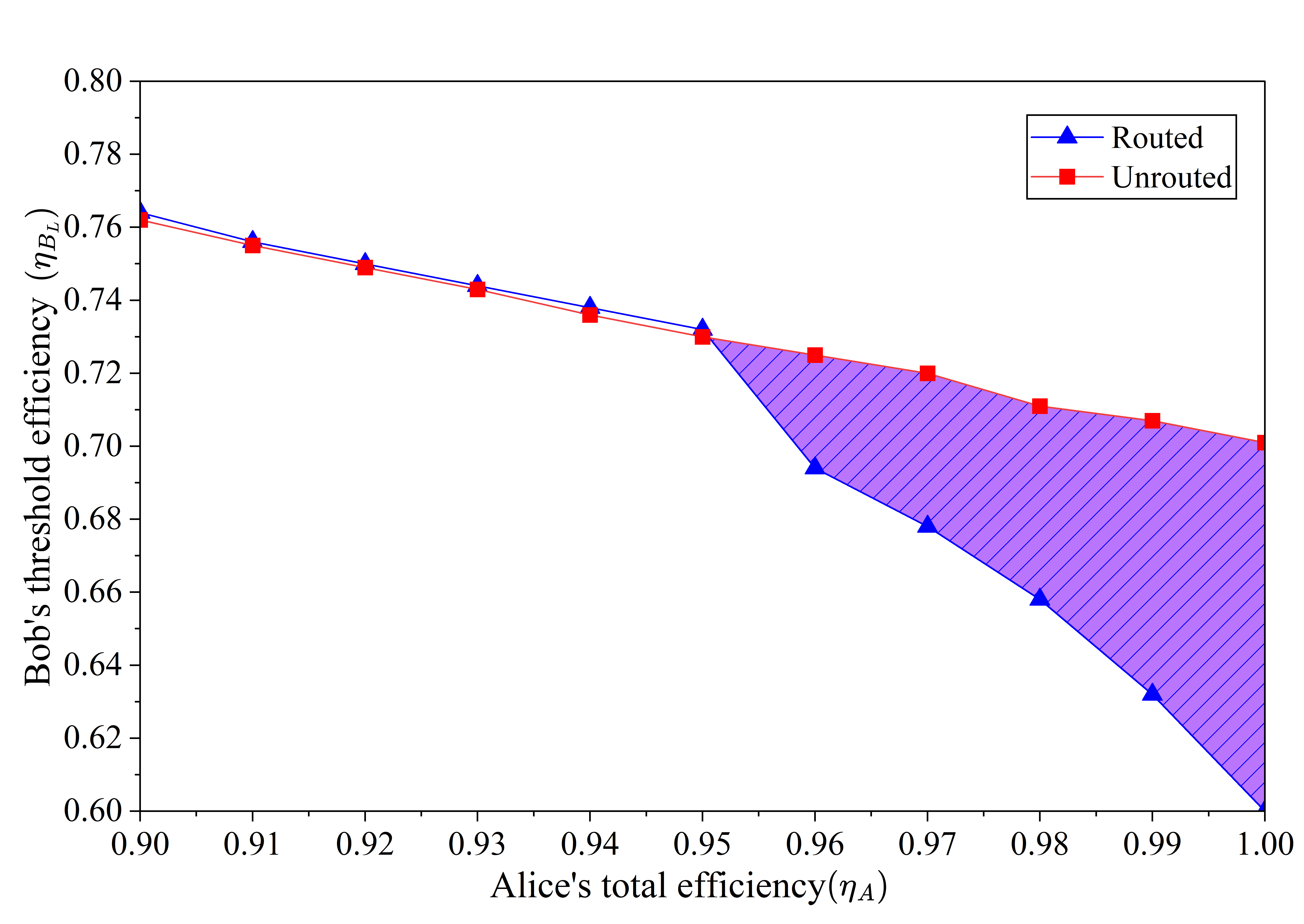}\\
        {\small (b)}
    \end{minipage}

    \vspace{0.5em}

    \begin{minipage}[t]{0.49\textwidth}
        \centering
        \includegraphics[width=\linewidth]{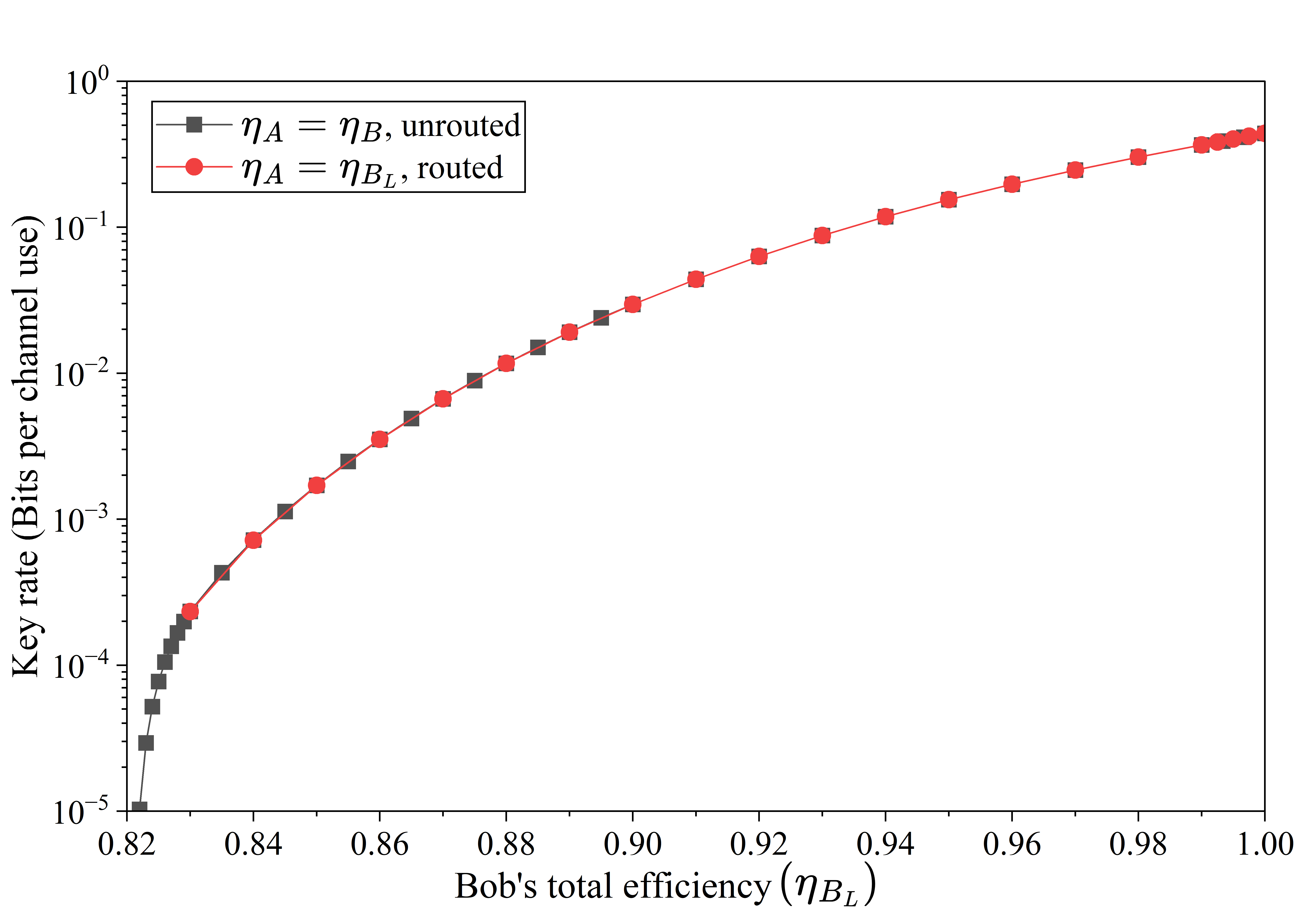}\\
        {\small (c)}
    \end{minipage}

    \caption{\textbf{Performance of routed and unrouted DIQKD}. (a)~Lower bounds on the asymptotic key rate as a function of Bob's total efficiency $\eta_{B_L}$ for different local efficiencies $\eta_{\mathrm{loc}}=\eta_A=\eta_{B_S}$. Solid and dashed curves represent routed and unrouted configurations respectively. (b)~Minimum total efficiency required at Bob's station to certify a positive secret key rate as a function of the local efficiency. The shaded region illustrates the additional loss tolerance enabled by routing. For ideal local efficiencies, routing reduces Bob's threshold efficiency from approximately 70\% to 60\%. (c)~Lower bounds on the asymptotic key as a function of Bob's total efficiency $\eta_{B_L}$, where the local efficiency is equal to Bob's total efficiency $\eta_{\mathrm{loc}}=\eta_A=\eta_{B_S}=\eta_{B_L}$ for the routed configuration and $\eta_{\mathrm{loc}}=\eta_{B_L}$ for the unrouted configuration. All detectors are assumed to have a dark count probability $p_{\text{DC}}$ of $10^{-6}$ per measurement. We optimize the mean photon number $\mu$, noisy preprocessing parameter $p_n$ and each of Alice's, Charlie's and Bob's displacement amplitude $\alpha,\beta_{S},\beta_L$ for each $\eta_{B_L}$.}
    \label{fig:KRplot}
\end{figure*}

Figure~\ref{fig:KRplot}(a) shows the key rates of our routed setup against an unrouted one. In the unrouted scenario, Alice directly transmits the other mode to Bob, and removes the optical switch and Charlie's station from the setup. We have the same optimization problem in Appendix B for the unrouted scenario, only that we remove Charlie's probability distribution and measurement operators. 

The solid and empty markers represent the points of a routed and unrouted scenario respectively. We observe that for low losses on Alice's and Charlie's laboratory we can decrease the efficiency thresholds for Bob's laboratory by up to $10\%$ relative to an unrouted scenario. Supposing that Bob possesses a lossless detector, the maximum achievable transmission distance for Bob is ~$11$ km, versus ~$7.75$ km for an unrouted protocol. 

Compared to the setup in Ref. \cite{LLPP25}, we are unable to reach thresholds as low as $50\%$. We attribute this difference to due to the use of two-mode squeezers, which emit multi-photon entangled states, and the use of displacement-based measurements instead of Pauli measurements. In Fig.~\ref{fig:KRplot}(b), we plot Bob's threshold efficiency requirements against the local efficiencies $\eta_A=\eta_{B_S}$. We find that the threshold for Alice's and Charlie's total efficiency such that a routed protocol outperforms an unrouted one is $\eta_A=\eta_{B_S} >94\%$. This is also observed in Ref.~\cite{LLPP25}, where improvements diminish for lower efficiencies, as these efficiencies are insufficient to certify Alice's device and measurements. Nevertheless, we have shown that relaxing the device constraints for routed Bell tests allow for observable reductions in efficiency thresholds, paving the way for an experimental demonstration of routed DI-QKD setups with current technology.

However, if Alice, Charlie and Bob all share the same detection efficiency, we observe different results. In Fig.~\ref{fig:KRplot}(c), we plot the key rates of a symmetric setup in the routed scenario (Alice, Bob and Charlie share the same efficiencies) and a symmetric setup in the unrouted scenario (Alice and Bob share the same efficiencies). In this case, we observe no improvements in efficiency thresholds, suggesting that advantages of routed setups must come from the asymmetry between Alice and Bob. 

\section{Conclusions}\label{sec5}
We considered a routed DI-QKD setup with standard quantum optics tools, replacing single-photon emitters and Pauli measurements in Refs.~\cite{TW24,LLPP25} with two-mode squeezed states, displacement operations and on-off detectors. We applied their techniques and utilized the numerical methods in Ref.~\cite{BFF} to compute key rates of our proposal. We show that the routed approach results in longer achievable distances, even if we relax the requirement of single-photon sources, with the added caveat that Alice's and Charlie's efficiencies must be sufficiently high.

A future direction of this work is to investigate a combination of single-photon interference based DI-QKD protocols with routed setups, as the former allows longer achievable distances. While this already has been done in Ref.~\cite{KBS26}, they only considered a setup with single-photon detectors and single-photon sources, and it will be interesting to see if we observe similar improvements. 

While Refs.~\cite{TW24,LLPP25} introduced methods to compute key rates of a routed protocol with finite rounds, no explicit plot was made, and we see it as another important direction for future work. We expect to see an increase in the relaxed thresholds computed in this paper. 

Lastly, we only considered a perfect optical switch, i.e. that it is completely lossless and introduces no delay when switching. For a realistic assessment of experimental feasibility of our protocol in real scenarios, this is also crucial to investigate, although we expect such considerations to not be trivial.


\bmsubsection*{Acknowledgments}
We thank Ernest Y.-Z. Tan and Edwin Peter Lobo for discussions on the numerical methods. This work was supported by JST Moonshot R\&D, Grant No. JPMJMS226C and Grant No. JPMJMS256E, JST CRONOS, Grant No. JPMJCS24N6, JST COI-NEXT, Grant No. JPMJPF2221, and JST ASPIRE, Grant No. JPMJAP2427. We acknowledge support from the European Union’s Horizon Europe research and innovation programme under the project “Quantum Secure Networks Partnership” (QSNP, Grant Agreement No. 101114043), the Danish National Research Foundation through the Center for Macroscopic Quantum States (bigQ, DNRF142), the Innovation Fund Denmark through the CyberQ project (Grant Agreement No. 3200-00035B) and the AccessQKD project (Grant Agreement No. 43560-00004B). M.I. was supported by JST SPRING, Grant No. JPMJSP2123.

\bmsubsection*{Conflicts of Interest}

The authors declare no conflicts of interest.

\bmsubsection*{Data Availability Statement}
The code used in this paper can be accessed in Ref. \cite{ABCODE}
\appendix
\section{Deriving Probability Distributions}

In this Appendix, we derive the probability distributions used for the numerical calculations in Section \ref{sec3}. In our protocol, the two-mode squeezed state is a Gaussian state and the beamsplitter model with the other mode coarse-grained to represent losses in the channels and detectors, is itself a Gaussian operation. We can thus formulate our probability distributions in the Gaussian quantum information framework \cite{Weedbrook2012}. 

First, let us denote an $N$ bosonic mode system with $\{\hat{a}_k,\hat{a}^\dagger_k\}^N_{k=1}$ its associated $N$ annihilation and creation operators respectively, which satisfy the commutation relations $[\hat{a}_i,\hat{a}_j^\dagger]=\delta_{ij}$ for all $i,j\in\{1,...,N\}$. From these operators we can define the quadrature field operators $\{\hat{q}_k,\hat{p}_k\}_{k=1}^N$, where $\hat{q}_i=\hat{a}_i+\hat{a}^\dagger_i$ and $\hat{p}=i(\hat{a}_i-\hat{a}^\dagger_i)$. 

The quantum state $\rho$ of such a system can be characterized by the Wigner characteristic function:
\begin{equation}
    \chi(\boldsymbol{\xi}):=\text{Tr}[\rho\mathcal{W}(\boldsymbol{\xi})],
\end{equation}
where $\mathcal{W}(\boldsymbol{\xi})$ is the Weyl operator defined as:
\begin{equation}
    \mathcal{W}(\boldsymbol{\xi}):=\exp(-i\boldsymbol{\hat{x}}^T\boldsymbol{\Omega}\boldsymbol{\xi}),
\end{equation}
$\boldsymbol{\Omega}$ is given by:
\begin{equation} \boldsymbol{\Omega}_n:=\bigoplus^{n/2}_{k=1}\boldsymbol{\omega}=\begin{pmatrix}
        \boldsymbol{\omega}\\
        & \ddots\\
        & &  \boldsymbol{\omega}
    \end{pmatrix}, 
    \hspace{0.5cm}\boldsymbol{\omega}=\begin{pmatrix}
        0 & 1\\
        -1 & 0
    \end{pmatrix},  
\end{equation}
$\boldsymbol{\hat{x}}=[\hat{q}_1,\hat{p}_1,...,\hat{q}_N,\hat{p}_N]^T\in\mathbb{R}^{2N}$ is a $2N$ vector of quadrature operators and $\boldsymbol{\xi}\in\mathbb{R}^{2N}$ is a real $2N$ vector.  

For Gaussian states, it is sufficient to characterize a state by its displacement vector $\textbf{d}$, and its covariance matrix $\Gamma$. The two-mode squeezed vacuum state is one such state, with a displacement vector given by the zero vector and a covariance matrix given by:
\begin{equation}
    \boldsymbol{\Gamma}_{\text{TMSV}}(\mu)=\begin{pmatrix}
        \nu\mathbb{I}_{2} & \sqrt{\nu^2-1}\mathbb{Z}_2\\
        \sqrt{\nu^2-1}\mathbb{Z}_2 &\nu\mathbb{I}_2
    \end{pmatrix},
\end{equation}where $\mathbb{Z}_2=\begin{pmatrix}
    1 & 0\\
    0 & -1
\end{pmatrix}$, $\mathbb{I}_n$ is the $n \times n$ identity matrix and $\nu=1+2\mu$, where $\mu$ is the mean photon number. 

We model losses as a beamsplitter operation with a coarse-grained environment mode. For a transmissivity $\tau$, the beam-splitter transformation on our quadratures can be described by:
\begin{equation}
    \textbf{S}_{\text{BS}}(\tau)=\begin{pmatrix}
        \sqrt{\tau}\mathbb{I}_2 & \sqrt{1-\tau}\mathbb{I}_2\\
        -\sqrt{1-\tau}\mathbb{I}_2 & \sqrt{\tau}\mathbb{I}_2
    \end{pmatrix}.
\end{equation}

We describe the initial system with the following covariance matrix:
\begin{equation}
    \boldsymbol{\Gamma}_{\text{ini}}=\boldsymbol{\Gamma}_{\text{TMSV},AB}(\mu) \oplus\mathbb{I}_{A'B'},
\end{equation}
where $A'$ and $B'$ indicate combined pure losses from Alice's and Bob's channel and detectors respectively, and $\oplus$ indicate the direct sum operation. Both the displacement operation and beamsplitter transformation are linear operators, allowing us to treat the detection losses first before the displacement operation. Instead of displacing by an amplitude $\alpha$ ($\beta$) prior to a detector loss, we displace by an amplitude $\sqrt{\eta_{A_D}}\alpha$ ($\sqrt{\eta_{B_D}}\beta$) after. For the optimization, this is of no consequence and we simply absorb the factor into our quantity. Furthermore, a cascade of beamsplitters, each with a vacuum input and a
traced-out output mode, is equivalent to a single such beamsplitter whose
transmissivity is the product of the individual transmissivities. Hence,
\begin{equation}
  \eta_{A} = \eta_{A_C}\,\eta_{A_D}, \qquad
  \eta_{B_{S/L}} = \eta_{B_{S/L,C}}\,\eta_{B_{S/L,D}},
\end{equation}
and we can treat Alice's, Charlie's and Bob's efficiencies as the product of their channel and detection efficiencies.

We treat the operations equivalently for Charlie and Bob, as their setups are virtually the same, only their efficiencies differ. The beamsplitter operation is expressed by:
\begin{equation}
    \textbf{S}_{\text{loss}}=\textbf{S}_{\text{BS},AA'}(\eta_{A'})\oplus\textbf{S}_{\text{BS,BB'}}(\eta_{B'}),
\end{equation}
and we can write the resulting transformation of the covariance matrix as:
\begin{equation}
    \boldsymbol{{\Gamma}'}_{ABA'B'}=\textbf{S}_{\text{loss}}\boldsymbol{\Gamma}_{\text{ini}}\textbf{S}_{\text{loss}}^\dagger.
\end{equation}
We trace out the subsystems $A'$ and $B'$ to find the covariance matrix of Alice's and Bob's state $\rho_{AB}$:
\begin{equation}
    \boldsymbol{\Gamma}_{AB}=\text{Tr}_{A'B'}[\boldsymbol{\Gamma}'_{ABA'B'}].
\end{equation}

Following is the displacement operation, which only results in a displaced vector $\textbf{d}_{AB}$:
\begin{equation}
    \textbf{d}_{AB}=2\begin{pmatrix}
        \text{Re}({\alpha}) & \text{Im}({\alpha}) & \text{Re}(\beta) & \text{Im}(\beta)
    \end{pmatrix},
\end{equation}
where $\alpha$ ($\beta$) is Alice's (Bob's) chosen displacement amplitude. 

For an on-off detector with dark count probability $p_{\text{DC}}$, the corresponding POVM is given as:
\begin{equation}
    \{(1-p_{\text{DC}})|0\rangle\langle0|,\mathbb{I}-(1-p_{\text{DC}})|0\rangle\langle0|\}.
\end{equation}

Then, we can derive the following probability distributions \cite{Ishihara2025LongDistance} $p(0,0|x,y_{S/L})$, $p_A(0|x)$ and $p_{B_{S/L}}(0|y_{S/L})$:
\begin{equation}
    p(0,0|x,y_{S/L})=\frac{4(1-p_{\text{DC}})^2}{\sqrt{\det[\boldsymbol{\Gamma}_{AB}+\mathbb{I_4}]}} \exp(-\frac{1}{2}\textbf{d}_{AB}(\boldsymbol{\Gamma}_{AB}+\mathbb{I}_4)^{-1}\textbf{d}_{AB}),
\end{equation}
\begin{equation}
    p_{A}(0|x)=\frac{2(1-p_{\text{DC}})}{\sqrt{\det[\boldsymbol{\Gamma}_{A}+\mathbb{I_2}]}} \exp(-\frac{1}{2}\textbf{d}_{A}(\boldsymbol{\Gamma}_{A}+\mathbb{I}_2)^{-1}\textbf{d}_{A}),
\end{equation}
\begin{equation}
    p_{B}(0|y_{S/L})=\frac{2(1-p_{\text{DC}})}{\sqrt{\det[\boldsymbol{\Gamma}_{B}+\mathbb{I_2}]}} \exp(-\frac{1}{2}\textbf{d}_{B}(\boldsymbol{\Gamma}_{B}+\mathbb{I}_2)^{-1}\textbf{d}_{B}),
\end{equation}
where $\boldsymbol{\Gamma}_A,\boldsymbol{\Gamma}_B,\textbf{d}_A,\textbf{d}_B$ are given by:
\begin{align}
    \boldsymbol{\Gamma}_A&=\text{Tr}_{B}[\boldsymbol{\Gamma}_{AB}],\\
    \boldsymbol{\Gamma}_B&=\text{Tr}_{A}[\boldsymbol{\Gamma}_{AB}],\\
    \textbf{d}_A&=\text{Tr}_{B}[\textbf{d}_{AB}],\\
    \textbf{d}_B&=\text{Tr}_{A}[\textbf{d}_{AB}].
\end{align}

As for the other distributions, they are expressed as follows:
\begin{align}
    p(0,1|x,y_{S/L})&=p_B(0|y_{S/L})-p(0,0|x,y_{S/L}),\\
    p(1,0|x,y_{S/L})&=p_A(0|y_{S/L})-p(0,0|x,y_{S/L}),\\
    p(1,1|x,y_{S/L})&=1-p_{A}(0|x)-p_B(0|y_{S/L})+p(0,0|x,y_{S/L}).
\end{align}

\section{Numerical Methods}
Here we briefly describe the NPA hierarchy and the numerical methods used in Section \ref{sec3}. Let us denote the set of Alice's measurement operators $\mathcal{A}=\{M_A^{a|x}\}$ on a Hilbert space $\mathcal{H}_A$. We define Bob's and Eve's analagously, labeling their set of measurement operators as $\mathcal{B}$ and $\mathcal{Z}$ respectively. Let $\mathcal{E}$ be the set of these measure operators along with the identity $\mathbb{I}$: $\mathcal{E}=\mathcal{A}\cup\mathcal{B}\cup\mathcal{Z}\cup\{\mathbb{I}\}$. Furthermore, let $\mathcal{O}=\{O_1,...,O_n\}$ be a set of $n$ operators which are linear combinations of elements in $\mathcal{E}$. From these operators we can construct a matrix $\boldsymbol{\Lambda}$ with elements: $\Lambda_{ij}=\langle\psi|O_i^\dagger O_j|\psi\rangle$ for some pure state $|\psi\rangle$. If a probability set $P$ admits a quantum realization, $\boldsymbol{\Lambda}$ is positive semidefinite, being a Gram matrix by construction. Imposing $\boldsymbol{\Lambda} \geq 0$ together with the linear constraints on its entries yields a semidefinite relaxation. The NCPOL2SDPA python library allows us to generate these semidefinite relaxations.

To lower bound the conditional von Neumann entropy $H(A|x^*E)$, the Brown-Fawzi-Fawzi (BFF) approach uses Gauss-Radau quadratures~\cite{BFF}. Let $\tilde{M}_A^{a|x}=(1-p_n)M_A^{a|x}+p_nM_A^{a\oplus 1|x}$ for $a\in\{0,1\}$, $t_i$ and $w_i$ the nodes and weights of an $m$-point Gauss-Radau quadrature on $[0,1]$ with an endpoint $t_m=1$, and $\gamma_i=\frac{3}{2}\max\{\frac{1}{t_i},\frac{1}{1-t_i}\}$. Then for the optimization in Eq.~(\ref{eq:optRep}) we have the following BFF formulation~\cite{BFF}:
\begin{equation}
\begin{aligned}
    c_m+\inf \hspace{1em}&\sum_{i=1}^{m-1}\frac{w_i}{t_i\ln 2}\sum_a\langle\psi|\tilde{M}_A^{a|x}(Z^{a,i}+(Z^{a,i})^*\\
    &+(1-t_i)Z^{a,i}(Z^{a,i})^*)+t_i(Z^{a,i})^*Z^{a,i})|\psi\rangle\\
    \text{s.t} 
    \hspace{1em}&\langle\psi|M_A^{a|x}N_{B_SE}^{b_{S}|y_{S}}|\psi\rangle=p(a,b_{S}|x,y_{S}) \hspace{0.5em}\forall a,b_S,x,y_S\\
    \hspace{1em}&\langle\psi|M_A^{a|x}M_{B_L}^{b_{L}|y_{L}}|\psi\rangle=p(a,b_{L}|x,y_{L}) \hspace{0.5em}\forall a,b_L,x,y_L\\
    &\sum_aM_A^{a|x}=\sum_{b_S}N_{B_SE}^{b_S|y_S}=\sum_{b_L} M_{B_L}^{b_L|y_L}=\mathbb{I} \hspace{1em}\forall x,y_S,y_L\\
    &M_A^{a|x}\geq0,N_{B_SE}^{b_S|y_S}\geq0, M_{B_L}^{b_L|y_L}\geq0 \hspace{1em}\forall a,b_{S/L},x,y_{S/L}\\
    &(Z^{a,i})^*Z^{a,i}\leq\gamma_i^2, Z^{a,i}(Z^{a,i})^*\leq \gamma_i^2 \hspace{1em}\forall a,i\\
    &[M_A^{a|x},N_{B_SE}^{b_S|y_S}]=[M_A^{a|x},M_{B_L}^{b_L|y_L}]=0 \hspace{1em}\forall a,x,b_{S/L},y_{S/L}\\
    &[M_A^{a|x},(Z^{b_L,i})^{(*)}]=[M_{B_L}^{b_L|y_L},(Z^{a,i})^{(*)}]=0  \hspace{1em}\forall a,x,b_{L},y_{L},i\\
    &M_A^{a|x},N_{B_SE}^{b_S|y_S},M_{B_L}^{b_L|y_L},Z^{a,i}\in B(\mathcal{H}) \hspace{1em}\forall a,x,b_{S/L},y_{S/L},i
 \end{aligned}
\end{equation}
where we take the infimum over all (pure) quantum states $|\psi\rangle$, $M_A^{a|x},N_{B_SE}^{b_S|y_S},M_{B_L}^{b_L|y_L}$ and $Z^{a,i}$ are bounded operators, $c_m=\frac{2p_n(1-p_n)}{m^2\ln2}+\sum_{i=1}^{m-1}\frac{w_i}{t_i\ln2}$, and $B(\mathcal{H})$ is the set of bounded operators over the Hilbert space $\mathcal{H}$. In our numerical calculations, we take $m=8$.

\bibliography{wileyNJD-Chicago}



\nocite{*}

\end{document}